\documentclass[prl,twocolumn,floatfix,nobibnotes]{revtex4}
\usepackage{graphicx,amsfonts,amssymb,amsmath, hyperref,multirow,array}
\usepackage[utf8]{inputenc}

\newif\ifhyper
\hypertrue
\ifhyper
\hypersetup{
  citecolor = {green},
  colorlinks = {true}, % false
  urlcolor = {blue} % magenta
}
\fi

\newlength{\ldag}
\begin{document}

\title{Towards unification of our understanding of scaling in plasmas: the modified Iroshnikov-Kraichnan model}

\author{O. Coquand} 
\email{oliver.coquand@univ-perp.fr}
\affiliation{Laboratoire de Modélisation Pluridisciplinaire et Simulations, Université de
Perpignan Via Domitia, 52 avenue Paul Alduy, F-66860 Perpignan, France}

%------------------------------------------------------------------------------

\begin{abstract}
	This study presents a new toy-model of plasma physics, trying to bind together results scattered all over the literature in order to get a better
	overall understanding of the physics of plasmas as a general physical object, and not just within a very specific context.
	We show that most of the landmark models of the field (Iroshnikov-Kraichnan, Kolmogorov, Goldreich-Sridhar, ...) can be recovered as special limits
	of our model.
	Finally, we show why the newly acquired tensorial structure of the model leads to an overall increase in complexity that allows for the different
	scaling regimes to have non-trivial attractive submanifolds.
\end{abstract}

\maketitle

\section{Introduction}

	Plasmas are ubiquitous in our universe.
	Depending on the sources, estimates varies, but in recent reference textbooks, their amount is consistently estimated above 90\% of the matter in the universe
	\cite{Balescu05,Galtier16,Beresnyak19,Galtier22}.
	This is in sharp contrast to our everyday experience on Earth where, on the ground, given the conditions of pressure and temperature, atoms and molecule
	are rather stable.
	Thus, most of the plasmas are found outside of the places we usually evolve in: the upper layers of the atmosphere (ionosphere), the magnetosheath of planets,
	the interstellar medium, the stellar winds, and more generally the stars interiors where nuclear fusion occurs.
	Actually, nuclear fusion represents one of the largely studied class of Earth plasmas since we try to master it to produce cleaner energy.

	In contrast to conventional matter, plasmas present unusual features that must be taken into account even in the simplest models: fractional dispersion relations
	at large distance, with exponents largely dependent on the model (5/4 for the Iroshnikov-Kraichnan case \cite{Iroshnikov64,Kraichnan65},
	11/6 in the Kolmogorov model \cite{Kolmogorov41a,Kolmogorov41b,Kolmogorov41c}, ...),
	strong anisotropies, like in the Goldreich-Sridhar model \cite{Goldreich95,Goldreich97} where it is estimated that the characteristic length parallel
	to the mean magnetic field
	scales as a function of the orthogonal one as $l_\parallel\sim l_\perp^{2/3}$ (this anisotropy has been confirmed even more rigorously in \cite{Galtier00}),
	and an explosion of the number of different modes to be taken into account,
	like in the Balescu model \cite{Balescu05}, a very simplified model of fusion plasma that already at lowest order presents 8 different fluctuation modes.

	As a result, most of the recent works on plasma physics have gone through the following path: (i) identify a system, (ii) use its specificities to simplify as
	much as possible the general plasma equations, (iii) solve the problem in its very particular setting, (iv) hope that everything stayed consistent in the derivation.
	While this logic has, without any doubts, helped to make huge progress, its main flaw is that our understanding of plasmas as a whole has gotten replaced by
	many specific models, the output of which are generally very hard to put together to get a consistent global picture.

\begin{figure}
		\begin{center}
			\includegraphics[scale=0.5]{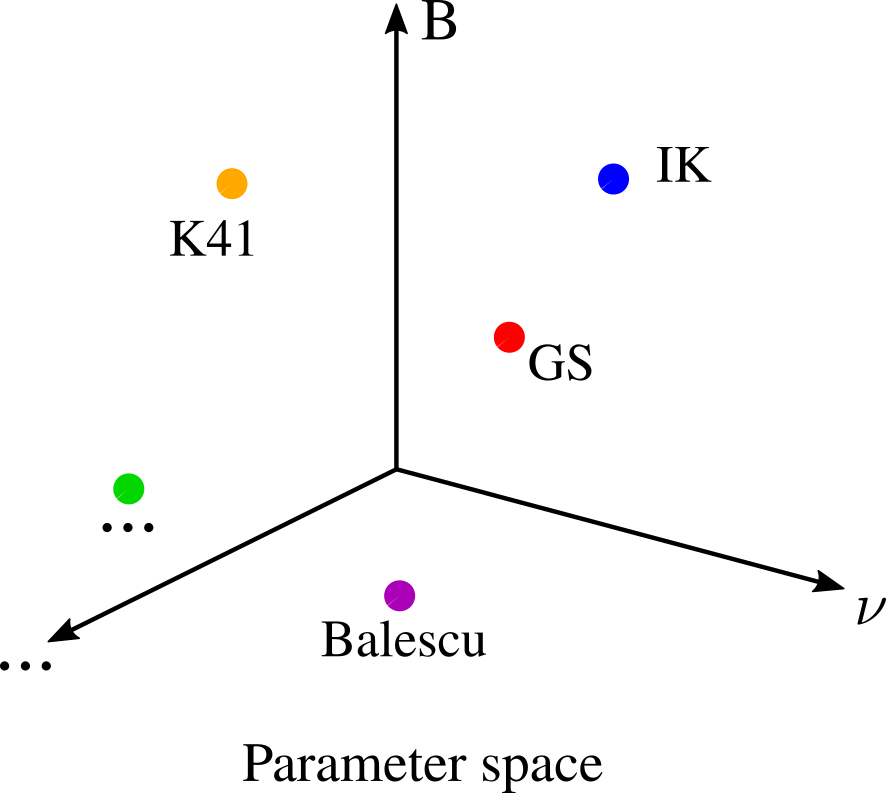}
		\end{center}
		\caption{Representation of the different plasma models as points in parameter space. IK corresponds to the Iroshnikov-Kraichnan model
			\cite{Iroshnikov64,Kraichnan65}, K41 to the
		incompressible turbulence model \cite{Kolmogorov41a,Kolmogorov41b,Kolmogorov41c}, GS to the Goldreich-Sridhar model
		\cite{Goldreich95} and Balescu to the toy model exposed in \cite{Balescu05} in chapter 2.}
		\label{figpara}
	\end{figure}

	Hence, in this work, we propose to explore a different path.
	Indeed, taking a step back, we can see the many models mentioned before as belonging to a same class of models, a "global plasma model", but with different characteristic
	parameters (see Fig. \ref{figpara}).
	Seen in this manner, the global profile of the models gets close to a renormalisation group picture: given a set of initial parameters at the microscopic scale,
	the fluctuations at intermediate scale will drive the equations towards a stable scaling regime (that we know exists from experiments) that depends on where the
	trajectory was initiated.
	This is a way of using a bottom-up instead of top-down approach.
	Of course, the complexity has not disappeared, it has merely been shifted here in the mapping of the attractive/repulsive basins of each of the possible
	stable scaling regimes.

	One difficulty in this program, obviously, is to find the appropriate global model: it should be complex enough to allow for the multiple scaling regimes to show up,
	yet simple enough to be solvable.
	In this paper, we present a variation on the Iroshnikov-Kraichnan model, allowing for the presence of a mean external magnetic field, as well as a random
	electromagnetic fluctuation field necessary to reproduce the results of Balescu.
	Although this should be still considered as a toy-model, being based on the Magneto-Hydodynamic (MHD) equations, it encompasses all the cases mentioned above,
	and, as we shall show, presents a global structure that allows for high hopes of solvability.

	The paper is organised as follows: in the second section, we present the modified Iroshnikov-Kraichnan (mIK) model, then we turn to a rapid scaling analysis
	to anticipate the renormalisation group flow study that should follow this one, and finally we conclude.

\section{The mIK model}

	The IK model is based on the MHD approximation, that is, matter is considered to be an incompressible fluid, and the magnetic field, modeled
	by Maxwell's equation, also follows a continuous, partial differential equation evolution:
	\begin{equation}
		\begin{split}
			& \rho\big(\partial_t u_\alpha + u_\beta\partial_\beta u_\alpha\big) + \partial_\alpha P -\varepsilon_{\alpha\beta\gamma}j_\beta B_\gamma
			- \nu\, \partial^2 u_\alpha=0\\
			& \partial\cdot\mathbf{u}=0 \\
			& \partial_t B_\alpha - \varepsilon_{\alpha\beta\gamma}\varepsilon_{\beta\theta\zeta}\partial_{\gamma}\big( u_\theta B_\zeta\big)
			- \eta\, \partial^2 B_\alpha=0\\
			& \partial\cdot\mathbf{B}=0
		\end{split}
	\end{equation}
	where $\mathbf{u}$ is the flow's velocity, $\rho$ its density, $P$ the pressure in the fluid, $\mathbf{B}$ the magnetic field, $j_\alpha=
	\varepsilon_{\alpha\beta\gamma}\partial_\beta B_\gamma /\mu_0$ is the electric current, $\varepsilon$ is the Levi-Civita connection,
	$\nu$ the fluid's kinematic viscosity, and $\eta$ is the magnetic diffusivity.

	\subsection{Symmetrizing the model}

		A first step towards simplifying the MHD equations above is to make use of Elsässer's variables \cite{Elsasser50}, defined from the velocity
		$\mathbf{u}$, and the rescaled
		magnetic field $\mathbf{b}=\mathbf{B}/\sqrt{\mu_0\rho}$ as:
		\begin{equation}
			\mathbf{z}= \mathbf{u}-\mathbf{b}\ ,\ \mathbf{w}=\mathbf{u}+\mathbf{b}
		\end{equation}
		which yields:
		\begin{equation}
			\begin{split}
				& (\partial_t + z_\beta\partial_\beta)w_\alpha - \nu_+ \partial^2 w_\alpha -\nu_- \partial^2 z_\alpha + \partial_\alpha P= 0 \\
				& (\partial_t + w_\beta\partial_\beta)z_\alpha - \nu_+ \partial^2 z_\alpha -\nu_- \partial^2 w_\alpha + \partial_\alpha P= 0 \\
				& \partial \cdot\mathbf{w} = 0 \\
				& \partial\cdot\mathbf{z} = 0
			\end{split}
		\end{equation}
		where $\nu_+$ and $\nu_-$ are two new constants homogeneous to viscosity coefficients.

		These equations are widely preferred to the original MHD ones due to their higher degree of symmetry.
		They are coupled through their non-linear advection term, as well as the second viscosity term.
		However, in order to generalise the model, we propose to go one step further.		

	\subsection{The meta-structure}
	
		Because the MHD equation in the Elsässer language are so close to each other, we propose to fuse them into a supra-field $\Phi$ as:
		\begin{equation}
			\Phi = \left(\begin{split}
					& w \\
					& z
				\end{split}\right)
		\end{equation}
		which leads to the equations:
		\begin{equation}
			\begin{split}
				& \big(\partial_t + (\Sigma_1\cdot\Phi)_\beta\partial_\beta\big)\Phi_\alpha - \nu_+\partial^2\Phi_\alpha 
				- \nu_-\partial^2(\Sigma_1\cdot\Phi)_\alpha + \partial_\alpha P = 0\\
				& \partial \cdot (\Sigma_0^{(1)}\cdot\Phi) = \partial \cdot (\Sigma_0^{(2)}\cdot\Phi) = 0
			\end{split}
		\end{equation}
		where now in the last equation, the derivative operator has four components.
		The matrix $\Sigma_1$ is the equivalent of the first Pauli matrix in the meta space, and $\Sigma_0^{(i)}$ are projectors on the two Elsässer subspaces:
		\begin{equation}
			\Sigma_1 = \left(\begin{array}{cc}
					0 & \mathbb{I} \\
					\mathbb{I} & 0
					\end{array} \right)\ ,\ 
					\Sigma_0^{(1)} = \left(\begin{array}{cc}
					\mathbb{I} & 0 \\
					0 & 0
					\end{array} \right)\ ,\ 
					\Sigma_0^{(2)} = \left(\begin{array}{cc}
					0 & 0 \\
					0 & \mathbb{I}
					\end{array} \right)
		\end{equation}

		These equations are particularly interesting due to their similarity with the incompressible Navier-Stokes problem: if we put aside the meta structure,
		we have in order (i) the time derivative, (ii) the advection term, (iii) the viscous dissipation, (iv) the pressure, and (v) the incompressibility condition
		in the second equation.

	\subsection{Generalisation}

		In order to deliver our promise and be able to encompass all the models cited in the introduction, we need to generalise our model slightly.
		For example, in the Balescu model, the fusion plasma is subjected to a random fluctuating electric field.
		Another example is the Goldreich-Sridhar model, in which a mean magnetic field acts on the fluid, generating the anisotropy (at least in the weak
		turbulence regime), which cannot emerge from the model presented above.

		Hence, we add to our equations two components: (i) the coupling to a deterministic external mean field magnetic force $\Psi_0$, (ii)
		the introduction of a random forcing $\mathbf{f}$.
		Since the incompressibility condition remains unchanged, we only give the first of the two equations of the model:
		\begin{equation}
			\begin{split}
				& \big(\partial_t + (\Sigma_1\cdot\Phi)_\beta\partial_\beta\big)\Phi_\alpha + \big(\Psi_0\big)_\beta\partial_\beta
				\big(\Sigma_3\cdot\Phi\big)_\alpha \\
				& - \nu_+\partial^2\Phi_\alpha 
				- \nu_-\partial^2(\Sigma_1\cdot\Phi)_\alpha + \partial_\alpha P = f_\alpha 
			\end{split}
		\label{eqmIK}
		\end{equation}
		In this equation, $\Sigma_3$ is the equivalent of the third Pauli matrix in the meta space:
		\begin{equation}
			\Sigma_3 = \left(\begin{array}{cc}
					\mathbb{I} & 0\\
					0 & -\mathbb{I}
					\end{array} \right)
		\end{equation}
		and the forcing profile is chosen to be Gaussian, with zero mean (like in Balescu's model), but with an unspecified kernel allowing for some structure as
		a function of scale:
		\begin{equation}
			\begin{split}
				& \left<f_\alpha(x)\right>=0 \\
				& \left<f_\alpha(x)f_\beta(y)\right> = D_{\alpha\beta}(x-y)
			\end{split}
		\end{equation}
		Eq. \ref{eqmIK}, together with the incompressibility condition, constitute the modified IK (mIK) model.

		It can be checked at this stage that in the limit $\Psi_0\rightarrow0$, $\nu_-\rightarrow0$, the equations transform into a set of two decoupled
		Navier-Stokes equations.

\section{Scaling analysis}

	\subsection{The mIK action}

		In order to study the scaling of our model, we are first going to re-express it in a field theory language.
		An action can be generated from the dynamical equations thanks to the Martin-Siggia-Rose-Janssen-de Dominicis \cite{Martin73,Janssen76,Dominicis76} formalism
		-- for brevity, we omitted the Lagrange multiplier related to incompressibility that does not play a role in the following --:
		\begin{equation}
			\begin{split}
				S[\varphi] &= \int_x\bigg[\overline{\Phi}_\alpha\Big\{\big(\partial_t + (\Sigma_1\cdot\Phi)_\beta\partial_\beta\big)\Phi_\alpha + 
						\big(\Psi_0\big)_\beta\partial_\beta \big(\Sigma_3\cdot\Phi\big)_\alpha \\
					   & - \nu_+\partial^2\Phi_\alpha - \nu_-\partial^2(\Sigma_1\cdot\Phi)_\alpha + \partial_\alpha P\big\} -
				   \overline{\Phi}*D*\overline{\Phi}\bigg]
			\end{split}
		\end{equation}
		where $\int_x$ is a shorthand notation for the integration in $D$ dimensions, $\varphi$ is a notation representing a generic, unspecified, field,
		$\overline{\Phi}$ is the response field associated to our supra velocity field $\Phi$, and $*$ is a convolution product.

		From this action, a naive power counting analysis can be conducted.
		Given the above mentioned proximity between this action and the Navier-Stokes action, and taking into account the fact that the tensors $\Sigma_i$ are
		transparent to scaling, the result is strictly similar to the Navier-Stokes case, which would point to the Kolmogorov K41 scaling as the only
		possible scaling for the modes in the mIK action.
		Interestingly, this is in good agreement with the predictions of Goldreich-Sridhar, if we let alone the longitudinal mode; but this mode is absent
		in the K41 scenario (it requires here the presence of an external field).

		However, it should be kept in mind that the naive scaling analysis is naive.
		It does not account for non-trivial contributions to the renormalisation group flow coming from the Feynman graphs, which can drive the flow towards
		new directions if they overcome the pure scaling contribution to the flow.

	\subsection{The effective action}

		To go further on the study of scaling, it is necessary to introduce the effective action $\Gamma$ defined as:
		\begin{equation}
			\int \mathcal{D}[\varphi]\,e^{-S[\varphi]-J\cdot\varphi}\bigg|_{J=0} =
			e^{-\Gamma[\phi]}\ ,\ \phi = \left<\frac{\delta S}{\delta \varphi}\right>\bigg|_{J=0}
		\end{equation}
		where $J$ are the sources associated with the microscopic fields $\varphi$, $J\cdot\varphi=\int_x J(x)\varphi(x)$,
		and $\phi$ are the associated macroscopic fields.

		The definition of $\Gamma$ at intermediate scales $\kappa$ is what defines a renormalisation group procedure; we will however not go into these
		details here since they are not necessary for our discussion that stays at a general level.
		To simplify, let us use the following ansatz, called Local Potential Approximation (LPA) for $\Gamma$:
		\begin{equation}
			\begin{split}
				\Gamma_\kappa[\phi] &= \int_x\bigg\{\overline{\Phi}_\alpha\Big[\partial_t\Phi_\alpha + (\Sigma_1\cdot\Phi)_\beta\partial_\beta\Phi_\alpha
							+\partial_\alpha \pi + \underset{\sim}{\nu_\kappa}\cdot\partial^2\Phi_\alpha \\
						    & +\theta_\kappa(\Psi_0)_{\beta,\kappa}\partial_\beta(\Sigma_3\cdot\Phi)_\alpha\Big]
						     + D_\kappa\overline{\Phi}*K*\overline{\Phi}\bigg\}
			\end{split}
		\end{equation}
		where $\pi$ is the macroscopic pressure field, to lighten notations, we kept the same notation for the microscopic and macroscopic supra-fields,
		and the terms that do not carry coupling constants do so due to symmetry, mostly the Galilean one, for reasons similar to the Navier-Stokes case
		studies in details in \cite{Canet16}.
		In order to shorten notation, the viscosity has been upgraded to a matrix: $\underset{\sim}{\nu_\kappa} = \nu_+\,\mathbb{I} + \nu_-\,\Sigma_1$.
		The Kernel has been changed to $D_\kappa\,K(x)$ to indicate that new contributions can arise in this term upon renormalisation and the initial
		form of the kernel $D(x)$ is not necessarily preserved.

	\subsection{Why tensors do matter?}

		From the effective action, one can define the following tensor:
	
		\begin{widetext}
		\begin{equation}
		\label{eqG2}
			\begin{split}
				\Gamma^{(2)}_\kappa[\phi] &= \left[\frac{\delta^2\Gamma_\kappa}{\delta\phi_\alpha(\omega,p)\delta\phi_\beta(-\omega,-p)}\right] \\
							  &= \left(\begin{array}{cccc}
									  \displaystyle 0 & i\omega\mathbb{I}+ \underset{\sim}{\nu_k}p^2 - i\Psi_0\cdot p \Sigma_3
											  & 0 & -ip_\alpha \\
									  \displaystyle -i\omega\mathbb{I} + \underset{\sim}{\nu_k}p^2+i\Psi_0\cdot p \Sigma_3
											  & D_\kappa K & -i p_\alpha & 0 \\
									  \displaystyle 0 & ip_\beta & 0 & 0 \\
									  \displaystyle ip_\beta & 0& 0 & 0 
							  \end{array}\right)
			\end{split}
		\end{equation}
		\end{widetext}

		This tensor is the inverse of the propagator tensor, that then takes the following structure:

		\begin{widetext}
			\begin{equation}
				G_\kappa = \left(\begin{array}{cccc}
						\displaystyle G_{\Phi\Phi} & G_{\Phi\overline{\Phi}} & 0 & i p_\alpha/p^2 \\
						\displaystyle G_{\overline{\Phi}\Phi} & 0 & i p_\alpha/p^2 & 0 \\
						\displaystyle 0 & -i p_\beta/p^2 & D_\kappa K/p^2 & \Gamma_{\kappa,\parallel}^{(\Phi,\overline{\Phi})} \\
						\displaystyle -ip_\beta/p^2 & 0 & \Gamma_{\kappa,\parallel}^{(\overline{\Phi},\Phi)} & 0
					\end{array}\right)
			\end{equation}
		\end{widetext}
		where $\Gamma_{\kappa,\parallel}^{(\Phi,\overline{\Phi})}$ is the longitudinal component of $\delta^2\Gamma_\kappa/\delta\Phi(p)\delta\overline{\Phi}(-p)$,
		that is, its full contraction with the longitudinal propagator $P_\parallel^{\alpha\beta}(p) = p^\alpha p^\beta/p^2$.

		The remaining components can be computed by inverting the tensor (\ref{eqG2}).
		We will focus on $G_{\Phi\overline{\Phi}}$ in the following since it is the only one necessary for the forthcoming discussion.
		The remaining $G_{\Phi\Phi}$ is very involved, and will be presented in a future study, where the renormalisation group flow of the mIK model will be studied in
		more details.
		After some algebra, it can be established that:

		\begin{widetext}
		\begin{equation}
			G_{\Phi\overline{\Phi}}(\omega,p) = \left(\begin{array}{cc}
					\displaystyle \frac{i\omega+ \nu_+ p^2 -i p\cdot\Psi_0}{(i\omega + \nu_+ p^2)^2 - \nu_-^2 p^4 + (p\cdot\Psi_0)^2} &
					\displaystyle \frac{-\nu_-p^2}{(i\omega + \nu_+ p^2)^2 - \nu_-^2 p^4 + (p\cdot\Psi_0)^2}\\
					\displaystyle \frac{-\nu_- p^2}{(i\omega + \nu_+ p^2)^2 - \nu_-^2 p^4 + (p\cdot\Psi_0)^2} &
					 \displaystyle \frac{i\omega+ \nu_+ p^2 +i p\cdot\Psi_0}{(i\omega + \nu_+ p^2)^2 - \nu_-^2 p^4 + (p\cdot\Psi_0)^2}
				\end{array}\right)
		\end{equation}
		\end{widetext}

		One can easily verify that the $\nu_-\rightarrow0$, $\Psi_0\rightarrow0$ limit gives back two uncoupled Navier-Stokes propagators in the corresponding sector.
		More importantly, it appears that, though the additional tensor structure brought by the meta Pauli matrices is transparent to naive power counting,
		the structure of the propagator matrix of the mIK model is highly non-trivial and different from that of the Navier-Stokes case.
		This is highly relevant as the propagators are one of the building block of any computation of the modification of the scaling properties at
		large scales when accounting for the fluctuations at intermediate scales.
		The renormalisation group flow diagram of the mIK model is thus a priori much more complex than that of the Stochastic Navier-Stokes model, or the
		initial Iroshnikov-Kraichnan model by the same token.
		Even though this is yet no proof that additional scaling regimes are present, it is a strong indication that, despite what naive power counting leads to
		believe, the present model could well be a suitable first toy-model of plasma physics seen as a whole rather than only very specific regimes.
		We insist on keeping the term "toy-model" here, as it is obvious that such a model cannot be suitable for high precision computations on a fusion
		plasma for example, that would require a separate equation for the ion fluid at least.

\section{Conclusions}

	All in all, we have shown that the IK model can be generalised to a toy-model encompassing a lot of the physics relevant both to astrophysics and fusion plasmas.
	The properties of the model that allow to present various scaling regimes are a priori encoded in the strong contribution of the non pure scaling
	part of the renormalisation group flow, that manifest itself notably in the new tensorial structure of the propagator.
	The proximity to the overall formulation to that of the Navier-Stokes model means that the mIK models inherits a lot of its properties, notably in terms of symmetries.
	This allows for hope that the mIK model is a reasonably solvable model that could shed a new light on plasma physics by shedding light on the links between the
	different specific models that are routinely studied.
	A full study of the renormalisation group flow will follow in a future paper.

\section*{Acknowledgements}

	I thank Pr. Iulian Petrişor for helpful discussion.
	This work was funded by the European Union via the project 101177485 — Across — ERASMUS-EDU-2024-EUR-UNIV.
	Views and opinions expressed are however those of the author(s) only and do not necessarily reflect those of
	the European Union or the ACROSS european university for cross-border knowledge sharing. Neither the European Union nor the granting authority can be held
	responsible for them.
	It has also received support from the Agence Nationale de la Recherche, via the France 2030 program, under the grant ANR-24-GURE-0001.

\bibliography{mIKI.bib}

\end{document}